\documentclass[a4paper,11pt]{article}
\usepackage{amsfonts}
\usepackage{amsmath}
\usepackage{amssymb}
\usepackage{graphicx}
\usepackage{array}
\usepackage{booktabs}
\usepackage{multirow}
\usepackage{makecell}
\usepackage{float}
\pdfoutput=1 

\usepackage{subcaption}
\usepackage{mymacros}
\usepackage{chngcntr}
\usepackage{verbatim}
\usepackage{amsthm}
\usepackage{graphics}
\usepackage{xcolor}
\usepackage{mathrsfs}
\usepackage{bbold}
\usepackage{cases}
\usepackage{epsfig}
\usepackage{epstopdf}
\usepackage{hyperref}
\usepackage{amsfonts}
\usepackage{hyperref}
\usepackage{jheppub} 

\usepackage[T1]{fontenc} 

\hypersetup{
	colorlinks=true,
	linkcolor=blue,
	filecolor=blue,
	urlcolor=blue,
	citecolor=blue,
}

\title{\boldmath  Chaos bound restoration and near-Nariai saturation for spinning particles in Kerr–Newman–de Sitter spacetime}

\author{Xiaowei Li$^a$\footnote{E-mail: xiaoweiliedu@hotmail.com},}
\author{Guoping Li$^b$\footnote{E-mail: gpliphys@yeah.net}}

\affiliation{$^a$ School of Mathematics, Physics and Statistics, Sichuan Minzu College, Kangding, 626001, People’s Republic of China}

\affiliation{$^b$ School of Physics and Astronomy, China West Normal University, Nanchong, 637000, People’s Republic of China}

\abstract{In this paper, we investigate the chaos bound for unstable circular orbits of neutral spinning test particles in Kerr--Newman--de Sitter spacetime. As the cosmological constant increases, the bound can be violated and subsequently restored, with the occurrence of restoration depending on the particle spin. In the cold limit, the radial Lyapunov exponent can remain finite and nonzero as the event-horizon surface gravity vanishes. In the Nariai limit, however, we analytically show that the ratio of the exponent to the surface gravity approaches unity independently of the particle spin and angular momentum. The coefficient of the first relative correction can change sign with the particle spin, determining whether the bound is approached from the satisfied or violated side. For the parameters considered, switching from fixed total angular momentum to matched orbital angular momentum reverses the linear spin response of the critical charge. The spin-induced reversal of the approach to saturation, however, persists under both constraints.}

\begin{document} 
	\maketitle
	\flushbottom
	
\section{Introduction}
\label{sec:introduction}

In classical gravitational systems, the Lyapunov exponent (LE) characterizes the local exponential growth of infinitesimal perturbations and has been widely employed to investigate particle dynamics in black hole spacetimes \cite{Cardoso2009,Pradhan2013,ChenWangJing2016}. For an unstable circular orbit, the radial LE measures the growth rate of radial perturbations with respect to a specified time parameter. Hashimoto and Tanahashi considered test particles maintained at unstable equilibrium positions near the horizon of a static, spherically symmetric black hole by external electromagnetic or scalar forces \cite{HashimotoTanahashi2017}. They showed that, in the near-horizon limit, the exponent approaches the surface gravity independently of the particle mass and the details of the external force. In the absence of additional sources of chaos, this result motivates the classical chaos bound $\lambda\leq\kappa$. Zhao et al.\ subsequently showed that subleading corrections to the near-horizon expansion can lead to violations of this bound in certain charged black hole backgrounds \cite{ZhaoLiLu2018}. Lei, Ge and their collaborators extended these investigations to circular motion and examined the effects of particle angular momentum, nonlinear electromagnetic interactions, black brane geometries and black hole thermodynamic stability on the validity of the bound \cite{LeiGeRan2021,LeiGe2022,LeiGe2023,LeiGeDalui2024}. In rotating black hole spacetimes, Gwak and collaborators systematically investigated the effects of black hole rotation, particle charge, orbital angular momentum and the cosmological constant on the violations \cite{KanGwak2022,Gwak2022,ParkGwak2024,LeeGwak2025}. They further demonstrated that the validity of the bound can depend on the choice of conformal frame in dilatonic black hole backgrounds \cite{LeeGwak2026}. The classical chaos bound and its possible violations have also been investigated in various other gravitational backgrounds \cite{DaluiMajhiMishra2019,Giataganas2022,YuChenGao2022,Jeong2023,GaoChenYuWang2022,Dutta2025,Bezboruah2025,Targema2026,DaluiBhattacharyaSingha2026}. Although motivated by the quantum chaos bound \cite{MSS2016,LarkinOvchinnikov1969,SekinoSusskind2008,ShenkerStanford2014,BlakeLiu2021}, this classical inequality compares the local orbital instability rate with the surface gravity and should not be regarded as a direct application of the quantum chaos bound to classical particle dynamics.

The presence of a positive cosmological constant enriches the horizon structure of rotating charged black holes \cite{Carter1968,GibbonsHawking1977,DehghaniKhajehAzad2003}. In Kerr--Newman--de Sitter (Kerr--Newman-dS) spacetime, the event horizon (EH) can merge with either the Cauchy horizon (IH) or the cosmological horizon (CH), giving rise to the cold and Nariai limits, respectively \cite{Nariai1999b}. Although the EH surface gravity vanishes in both limits, the two types of horizon degeneracy impose different geometric constraints on particle orbits. In particular, as the Nariai limit is approached, the radial interval between the EH and CH available for exterior circular motion shrinks. The cosmological constant therefore affects not only the surface gravity but also the radial instability of particle orbits through changes in the background geometry. Park and Gwak investigated the chaos bound for charged particles in Kerr--Newman--dS spacetime and found that violations of the bound can persist in the near-Nariai regime \cite{ParkGwak2024}. These observations raise two related questions. Can the competition between the radial LE and the EH surface gravity lead to a restoration of the chaos bound following its violation as the cosmological constant increases? Do the exponent and the surface gravity exhibit the same leading-order behavior as the EH and CH coalesce? Even if both quantities vanish in the Nariai limit, the vanishing of their difference alone is insufficient to establish asymptotic saturation of the bound.

The intrinsic spin of a test particle modifies its circular orbits and radial stability through spin--curvature coupling. Previous studies have demonstrated that this coupling can substantially affect the orbital dynamics and stability of spinning particles in black hole spacetimes \cite{SuzukiMaeda1997,Semerak1999,CiouHsiehLee2025}. More recently, the influence of particle spin on the chaos bound has been investigated in Reissner--Nordstr\"om (RN), Einstein--Euler--Heisenberg--anti-de Sitter (EEH--AdS) and Kerr--Newman--AdS spacetimes, revealing that spin--curvature coupling can modify the conditions for violation of the bound \cite{YangChenLiu2026,LiChenLi2026,ChenYangLiu2026}. However, the presence of a CH introduces a distinct mechanism of horizon degeneracy that is absent in asymptotically flat and AdS spacetimes. It remains unclear whether particle spin can alter the restoration of the chaos bound following its violation and determine the direction from which the bound is approached in the near-Nariai regime. Furthermore, for a spinning particle, the conserved total angular momentum contains both orbital and spin-dependent contributions. Varying the particle spin at fixed total angular momentum therefore generally changes its orbital angular momentum. Consequently, the spin dependence of the chaos bound may depend on the angular momentum constraint imposed in the comparison. Comparing the bound under fixed total angular momentum and matched orbital angular momentum allows us to assess how the choice of constraint affects the spin response of the critical conditions.

In this work, we investigate the radial LE of unstable circular orbits of neutral spinning test particles in Kerr--Newman--dS spacetime and its relation to the chaos bound. We first examine the evolution of the exponent and the EH surface gravity with the cosmological constant for different particle spins and angular momenta. By determining the critical curves separating the regions where the chaos bound is satisfied and violated in the cosmological constant--black hole charge parameter plane, we identify the conditions for violation and subsequent restoration of the bound and their dependence on particle spin. We then examine the spin dependence of the critical curves under fixed total angular momentum and matched orbital angular momentum to determine how the choice of constraint affects the spin response of the critical charge. Finally, we compare the orbital instabilities near the cold and Nariai limits and perform a near-Nariai expansion to analytically determine the leading-order behavior of the exponent and the surface gravity, together with the first relative correction to their ratio. This analysis elucidates the asymptotic saturation of the chaos bound and the role of particle spin in determining the direction from which saturation is approached.

The remainder of this paper is organized as follows. In Section~\ref{sec2}, we introduce the Kerr--Newman--dS geometry and its horizon structure, describe the equatorial motion of neutral spinning particles, and derive the radial LE of unstable circular orbits. In Section~\ref{sec3}, we investigate the violation and restoration of the chaos bound, determine the corresponding critical curves, and examine their dependence on the angular momentum constraint. In Section~\ref{sec:spin_reversal}, we analytically investigate the near-Nariai scaling of the exponent and the EH surface gravity and elucidate the spin-dependent approach to the chaos bound. Our conclusions are presented in Section~\ref{sec5}. The details of the near-Nariai expansion are provided in Appendix~\ref{app:near_nariai}.

\section{Spinning particle dynamics in Kerr–Newman–de Sitter spacetime}
\label{sec2}

\subsection{Geometry and horizon structure}
\label{sec2.1}

In Boyer--Lindquist coordinates $(t,r,\theta,\phi)$, the four-dimensional Kerr--Newman--de Sitter metric takes the form

\begin{align}
ds^2={}&-\frac{\Delta_r}{\rho^2}
\left(dt-\frac{a\sin^2\theta}{\Xi}d\phi\right)^2
+\frac{\rho^2}{\Delta_r}dr^2
+\frac{\rho^2}{\Delta_\theta}d\theta^2
\nonumber\\
&+\frac{\Delta_\theta\sin^2\theta}{\rho^2}
\left(a\,dt-\frac{r^2+a^2}{\Xi}d\phi\right)^2,
\label{eq:metric}
\end{align}

\noindent where

\begin{align}
\Delta_r&=(r^2+a^2)\left(1-\frac{\Lambda r^2}{3}\right)-2Mr+Q^2,
\label{eq:Delta_r}\\
\rho^2&=r^2+a^2\cos^2\theta,\quad
\Delta_\theta=1+\frac{\Lambda a^2}{3}\cos^2\theta,\quad
\Xi=1+\frac{\Lambda a^2}{3}.
\label{eq:metric_functions}
\end{align}

\noindent Here, $M$, $a$ and $Q$ denote the mass, rotation and electric charge parameters, respectively, and $\Lambda>0$ is the cosmological constant. In the nondegenerate black hole regime, $\Delta_r$ has four distinct real roots satisfying $r_{\rm n}<0<r_-<r_+<r_{\rm c}$, where $r_-$, $r_+$ and $r_{\rm c}$ denote the IH, EH and CH radii, respectively. The radial function can be factorized as

\begin{equation}
\Delta_r=\frac{\Lambda}{3}(r-r_{\rm n})(r-r_-)(r-r_+)(r_{\rm c}-r),
\label{eq:Delta_factorization}
\end{equation}

\noindent where $r_{\rm n}=-(r_-+r_++r_{\rm c})$. We consider circular orbits in the region $r_+<r_0<r_{\rm c}$, where $\Delta_r>0$.

Using Eq.~\eqref{eq:Delta_factorization}, the magnitudes of the surface gravities at the EH and CH are given by

\begin{align}
\kappa_+&=\frac{\Lambda(r_+-r_{\rm n})(r_+-r_-)(r_{\rm c}-r_+)}{6(r_+^2+a^2)},
\label{eq:kappa_plus}\\
\kappa_{\rm c}&=\frac{\Lambda(r_{\rm c}-r_{\rm n})(r_{\rm c}-r_-)(r_{\rm c}-r_+)}
{6(r_{\rm c}^2+a^2)}.\label{eq:kappa_c}
\end{align}

\noindent The coalescence of two horizons corresponds to a double root $r_{\rm d}$ of $\Delta_r$, satisfying $\Delta_r(r_{\rm d})=\Delta_r'(r_{\rm d})=0$. The EH surface gravity vanishes in two distinct limits. In the cold limit ($r_-\to r_+$)~\cite{ParkGwak2024}, characterized by $\Delta_r''(r_{\rm d})>0$, the CH remains distinct and $\kappa_{\rm c}$ remains finite and nonzero. In the Nariai limit ($r_+\to r_{\rm c}$), characterized by $\Delta_r''(r_{\rm d})<0$, both surface gravities vanish at the same leading order, with $\kappa_{\rm c}/\kappa_+\to1$. We exclude the ultracold limit, in which all three positive roots coincide.

\subsection{Equatorial motion of neutral spinning particles}
\label{sec2.2}

We consider a neutral spinning test particle moving in the Kerr--Newman--dS spacetime. Within the pole--dipole approximation, its motion is governed by the Mathisson--Papapetrou--Dixon (MPD) equations \cite{Mathisson1937,Papapetrou1951,Dixon1974},

\begin{align}
\frac{Dp^\mu}{D\tau}
&=-\frac{1}{2}R^\mu{}_{\nu\alpha\beta}u^\nu S^{\alpha\beta},
\label{eq:MPD1}\\
\frac{DS^{\mu\nu}}{D\tau}
&=p^\mu u^\nu-p^\nu u^\mu,
\label{eq:MPD2}
\end{align}

\noindent where $u^\mu=dx^\mu/d\tau$ is the four-velocity, $\tau$ is the proper time, and $R^\mu{}_{\nu\alpha\beta}$ is the Riemann tensor. The four-momentum $p^\mu$ and spin tensor $S^{\mu\nu}$ are normalized by the particle mass $m$. We neglect electromagnetic multipole moments and higher gravitational multipoles. The black hole charge therefore affects the particle motion solely through the background geometry.

To close the system, we adopt the Tulczyjew--Dixon spin supplementary condition (TDSSC) \cite{Tulczyjew1959,Dixon1970},

\begin{equation}
S^{\mu\nu}p_\nu=0.
\label{eq:TDSSC}
\end{equation}

\noindent The mass and spin normalization conditions are

\begin{equation}
p^\mu p_\mu=-1,\quad \frac{1}{2}S^{\mu\nu}S_{\mu\nu}=s^2,
\label{eq:norm}
\end{equation}

\noindent where $s$ denotes the signed specific spin. For $a>0$, positive and negative values of $s$ correspond to spin orientations parallel and antiparallel to the black hole rotation axis, respectively.

We restrict the motion to the equatorial plane, with the particle spin orthogonal to the orbital plane, so that

\begin{equation}
\theta=\frac{\pi}{2},\quad
p^\theta=u^\theta=0,\quad
S^{\theta\mu}=0.
\label{eq:equatorial}
\end{equation}

\noindent Unless otherwise stated, all metric functions and their radial derivatives are henceforth evaluated on the equatorial plane. Combining Eqs.~\eqref{eq:TDSSC} and~\eqref{eq:norm}, we obtain the independent nonvanishing components of the spin tensor,

\begin{equation}
S^{tr}=-2\sigma p_\phi,\quad S^{t\phi}=2\sigma p_r,\quad S^{r\phi}=-2\sigma p_t,
\label{eq:spin_components}
\end{equation}

\noindent with  $\sigma=\frac{s\Xi}{2r}$. For a Killing vector $\xi^\mu$, the MPD equations admit the conserved quantity

\begin{equation}
C_\xi=p_\mu\xi^\mu+\frac{1}{2}S^{\mu\nu}\nabla_\mu\xi_\nu.
\label{eq:Killing_constant}
\end{equation}

\noindent The stationary and axial Killing vectors give rise to the conserved specific energy $E$ and total specific angular momentum $J$, respectively. Using Eq.~\eqref{eq:spin_components}, we find

\begin{align}
E&=-p_t+\sigma p_tg_{t\phi}'-\sigma p_\phi g_{tt}',
\label{en}\\
J&=p_\phi+\sigma p_\phi g_{t\phi}'-\sigma p_tg_{\phi\phi}'.
\label{angular}
\end{align}
\noindent The spin-dependent contributions arise from the coupling of the spin tensor to the gradients of the Killing vectors. Consequently, fixing $J$ allows the orbital contribution $p_\phi$ to vary with the particle spin and orbital radius.

Solving Eqs.~\eqref{en} and~\eqref{angular} for the covariant momentum components yields

\begin{equation}
p_t=-\frac{\mathcal N_t}{\mathcal C},\quad
p_\phi=\frac{\mathcal N_\phi}{\mathcal C},
\label{eq:momentum_components}
\end{equation}

\noindent where

\begin{equation}
\mathcal N_t=(1+\sigma g_{t\phi}')E+\sigma g_{tt}'J,\quad
\mathcal N_\phi=(1-\sigma g_{t\phi}')J-\sigma g_{\phi\phi}'E,\quad
\mathcal C=1-s^2\left(\frac{M}{r^3}-\frac{Q^2}{r^4}-\frac{\Lambda}{3}\right).
\end{equation}

\noindent We restrict our analysis to the regular region in which $\mathcal C\neq0$. Substituting Eq.~\eqref{eq:momentum_components} into the mass-shell condition gives the radial momentum equation

\begin{equation}
p_r^2=\mathcal P(r;E,J,s),
\label{eq:radial_momentum}
\end{equation}

\noindent with

\begin{equation}
\mathcal P(r;E,J,s)
=\frac{r^2}{\Delta_r^2}
\left[
\frac{\Xi^2}{\mathcal C^2}
\left(g_{\phi\phi}\mathcal N_t^2
+2g_{t\phi}\mathcal N_t\mathcal N_\phi
+g_{tt}\mathcal N_\phi^2\right)
-\Delta_r
\right].
\label{eq:radial_function}
\end{equation}
\noindent In the spinless limit, $\mathcal C=1$, $p_t=-E$ and $ p_\phi= J$, and Eq.~\eqref{eq:radial_function} reduces to the radial equation for equatorial timelike geodesics.

\subsection{Circular orbits and the radial LE}
\label{sec2.3}

Under the TDSSC, the four-velocity and four-momentum of a spinning particle are generally not parallel. Differentiating Eq.~\eqref{eq:TDSSC} along the worldline and using the MPD equations, we obtain $u^\mu\propto v^\mu$, where

\begin{equation}
v^\mu=\left[(\mathcal I-\mathcal B)^{-1}\right]^\mu{}_\nu p^\nu,
\qquad
\mathcal B^\mu{}_\nu=\frac{1}{2}S^{\mu\rho}R_{\rho\nu\alpha\beta}S^{\alpha\beta},
\label{eq:auxiliary_velocity}
\end{equation}

\noindent and $\mathcal I$ denotes the identity tensor. We restrict our analysis to regular configurations for which $\mathcal I-\mathcal B$ is invertible and the four-velocity is future-directed and timelike. For equatorial motion, the radial velocity with respect to the coordinate time $t$ can be written as

\begin{equation}
\frac{dr}{dt}=\frac{v^r}{v^t}=\mathcal H(r)p_r,\qquad
\mathcal H(r)=\left.\frac{v^r}{p_rv^t}\right|_{p_r^2=\mathcal P(r)}.
\label{eq:radial_velocity}
\end{equation}

\noindent For the equatorial configurations considered here, $v^r$ is odd in $p_r$, whereas $v^t$ is even. Consequently, $\mathcal H$ is independent of the sign of $p_r$ on the mass shell. Its value at a regular circular orbit is defined by the continuous limit $\mathcal H_0=\lim_{r\to r_0}\mathcal H(r)$.

Differentiating Eq.~\eqref{eq:radial_momentum} with respect to $t$ and using Eq.~\eqref{eq:radial_velocity}, we obtain the reduced radial system

\begin{equation}
\frac{dr}{dt}=\mathcal H(r)p_r,\qquad
\frac{dp_r}{dt}=\frac{1}{2}\mathcal H(r)\mathcal P'(r).
\label{eq:radial_system}
\end{equation}
\noindent The second equation is obtained for $p_r\neq0$ and extends continuously to a regular circular orbit. All radial derivatives of $\mathcal P$ are taken at fixed $E$, $J$, $s$ and black hole parameters. An unstable circular orbit of radius $r_0$ satisfies

\begin{equation}
\mathcal P(r_0)=\mathcal P'(r_0)=0,\qquad
\mathcal P''(r_0)>0,
\label{eq:circular_conditions}
\end{equation}

\noindent with $r_+<r_0<r_{\rm c}$ and $0<|\mathcal H_0|<\infty$. For a given background and fixed $(J,s)$, the first two conditions determine the orbital radius and the corresponding conserved energy on each circular-orbit branch. Since the mass-shell condition alone does not guarantee a timelike worldline, we additionally require

\begin{equation}
\mathcal T_0=\left.\left(g_{tt}+2g_{t\phi}\Omega_0+g_{\phi\phi}\Omega_0^2\right)\right|_{r=r_0}<0,
\qquad u_0^t>0,
\label{eq:timelike}
\end{equation}
\noindent where $\Omega_0=(v^\phi/v^t)_{r=r_0}$ is the orbital angular velocity.

Linearizing Eq.~\eqref{eq:radial_system} about the circular orbit $(r_0,0)$ yields

\begin{equation}
\frac{d}{dt}\begin{pmatrix}
\delta r\\\delta p_r\end{pmatrix}
=\begin{pmatrix}0 & \mathcal H_0\\\frac{1}{2}\mathcal H_0\mathcal P''(r_0) & 0\end{pmatrix}
\begin{pmatrix}\delta r\\\delta p_r\end{pmatrix}.
\label{eq:linearized_system}
\end{equation}
\noindent The positive eigenvalue of the linearized system defines the radial LE with respect to the coordinate time $t$, whose square is given by

\begin{equation}
\lambda^2=\frac{1}{2}\mathcal H_0^2\mathcal P''(r_0).
\label{eq:LE}
\end{equation}

\noindent The spin dependence of the radial LE arises from the radial momentum function, the momentum--velocity relation and the spin-induced shifts in the orbital radius and conserved energy.

\section{Violation and restoration of the chaos bound}
\label{sec3}

In this section, we use Eqs.~\eqref{eq:LE} and~\eqref{eq:kappa_plus} to investigate numerically the violation and restoration of the chaos bound by comparing the radial LE with the EH surface gravity. For this purpose, we introduce the dimensionless quantities

\begin{equation}
\bar r=\frac{r}{M},\quad \bar a=\frac{a}{M},\quad \bar Q=\frac{Q}{M},\quad 
\bar\Lambda=\Lambda M^2,\quad \bar j=\frac{J}{M},\quad \bar s=\frac{s}{M}.
\label{eq:dimensionless}
\end{equation}

\noindent In particular, $\bar r_-$, $\bar r_+$, $\bar r_{\rm c}$ and $\bar r_0$ denote the dimensionless radii of the IH, the EH, the CH and the unstable circular orbit, respectively. The dimensionless radial LE and surface gravities are defined as

\begin{equation}
\bar\lambda=M\lambda,\qquad
\bar\kappa_+=M\kappa_+,\qquad
\bar\kappa_{\rm c}=M\kappa_{\rm c}.
\end{equation}

\noindent To characterize the radial instability relative to the EH surface gravity, we introduce the chaos-bound indicator
\begin{equation}
\Delta_+=\bar\lambda^2-\bar\kappa_+^2.
\label{eq:chaos_bound}
\end{equation}

\noindent The chaos bound is violated for $\Delta_+>0$, saturated for $\Delta_+=0$ and strictly satisfied for $\Delta_+<0$. 

For each set of background and particle parameters, we first determine the horizon radii by solving $\Delta_r=0$. We then solve the circular-orbit conditions in Eq.~\eqref{eq:circular_conditions} simultaneously for the orbital radius and the conserved energy, retaining only unstable circular orbits satisfying the regularity and timelike conditions specified in Section~\ref{sec2.3}. The radial derivatives entering the exponent are evaluated at fixed $E$, $J$ and $s$. Near the Nariai limit, we use the horizon separation to resolve the approach to horizon degeneracy and evaluate the normalized deviation introduced below. 

\subsection{Spin-dependent violation and restoration}
\label{sec3.1}

\begin{figure*}[htbp]
	\centering
	\subcaptionbox{}{\includegraphics[width=0.4\textwidth]{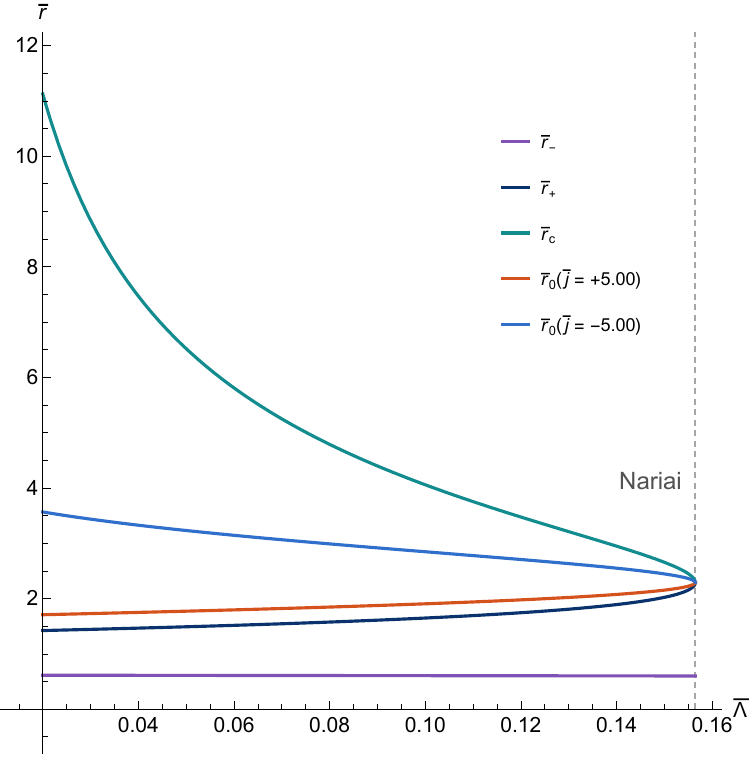}}\hspace{0.0\textwidth}
	\subcaptionbox{}{\includegraphics[width=0.4\textwidth]{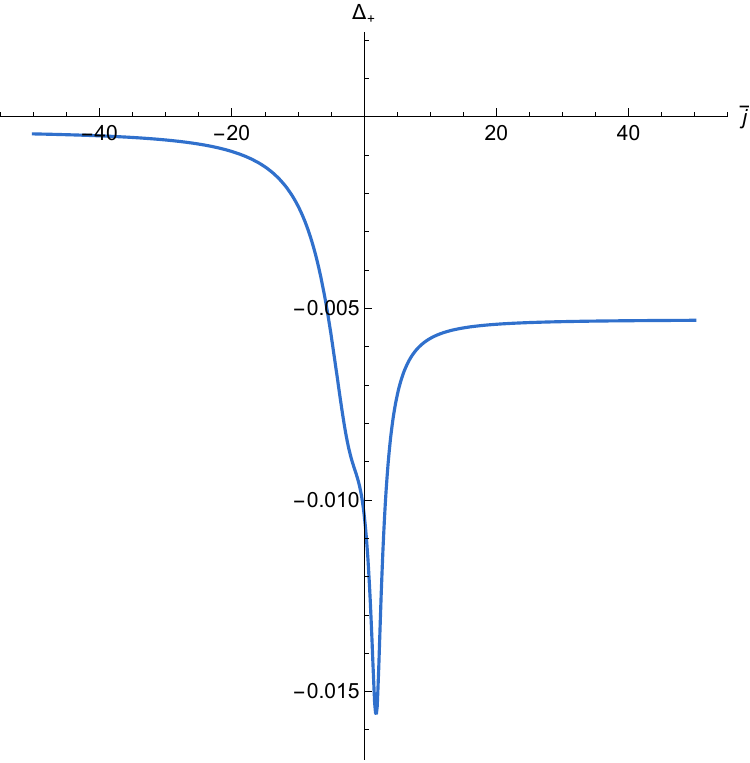}}
	\caption{Horizon structure and radial instability of spinless neutral particles in Kerr--Newman--dS spacetime.	(a) Horizon radii $\bar r_-$, $\bar r_+$ and $\bar r_{\rm c}$ and unstable circular-orbit radii $\bar r_0 $ as functions of $\bar\Lambda$ for $\bar a=0.55$, $\bar Q=0.742$ and 	$\bar j=\pm5.00$. (b) $\Delta_+$ as a function of $\bar j$ for $\bar a=0.73$, $\bar Q=0.40$ and $\bar\Lambda=0.05$.}
	\label{fig1}
\end{figure*}

To establish a reference for assessing the effects of particle spin on the chaos bound, we first consider neutral spinless particles. Figure~\ref{fig1} illustrates the horizon structure of Kerr--Newman--dS black holes and the radial instability of circular orbits of neutral test particles. Panel~(a) shows the horizon radii and the radii of unstable circular orbits as functions of $\bar\Lambda$. As $\bar\Lambda$ increases, the IH radius $\bar r_-$ decreases only slightly, whereas the EH radius $\bar r_+$ increases and the CH radius $\bar r_{\rm c}$ decreases. Consequently, the radial coordinate interval between the EH and CH progressively shrinks. The two unstable circular-orbit branches exhibit opposite responses to increasing $\bar\Lambda$. The orbital radius $\bar r_0$ increases for $\bar j=+5.00$ and decreases for $\bar j=-5.00$. Throughout the nondegenerate regime shown in panel~(a), both orbits lie between the EH and CH, with the positive angular momentum orbit lying closer to the EH. As the Nariai limit is approached, the two horizons coalesce and both orbital radii approach the common horizon radius. This convergence follows from the shrinking coordinate interval available to the orbits and does not imply that they occupy the same relative position between the two horizons. 

Panel~(b) shows the chaos-bound indicator $\Delta_+$ as a function of the total specific angular momentum $\bar j$ for spinless neutral particles on a fixed Kerr--Newman--dS background. Throughout the range considered, $\Delta_+$ remains negative, indicating that the chaos bound is satisfied for all the unstable circular orbits shown. As $\bar j$ increases, $\Delta_+$ initially decreases, reaches a minimum at a small positive value of $\bar j$ and subsequently increases. Since the EH surface gravity $\bar\kappa_+$ is independent of $\bar j$, the angular momentum dependence of $\Delta_+$ arises entirely from that of the radial LE. The minimum of $\Delta_+$ therefore corresponds to the weakest radial instability among the orbits considered. At large $|\bar j|$, both branches gradually flatten, with the negative angular momentum branch exhibiting a larger radial LE and lying considerably closer to the chaos bound than the positive angular momentum branch at the same $|\bar j|$. This asymmetry is already present in the absence of particle spin and reflects the dependence of the orbital dynamics on the direction of angular momentum in a rotating spacetime. The proximity of the negative angular momentum branch to the bound motivates our subsequent investigation of how the cosmological constant and particle spin affect the violation and restoration of the chaos bound along this branch.

\begin{figure*}[htbp]
	\centering
	\subcaptionbox{}{\includegraphics[width=0.32\textwidth]{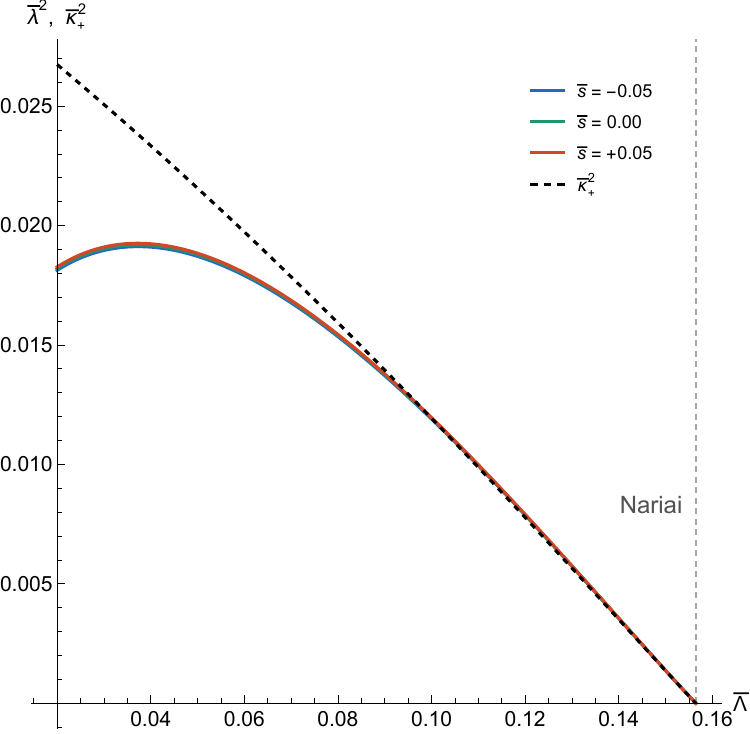}}
	\subcaptionbox{}{\includegraphics[width=0.32\textwidth]{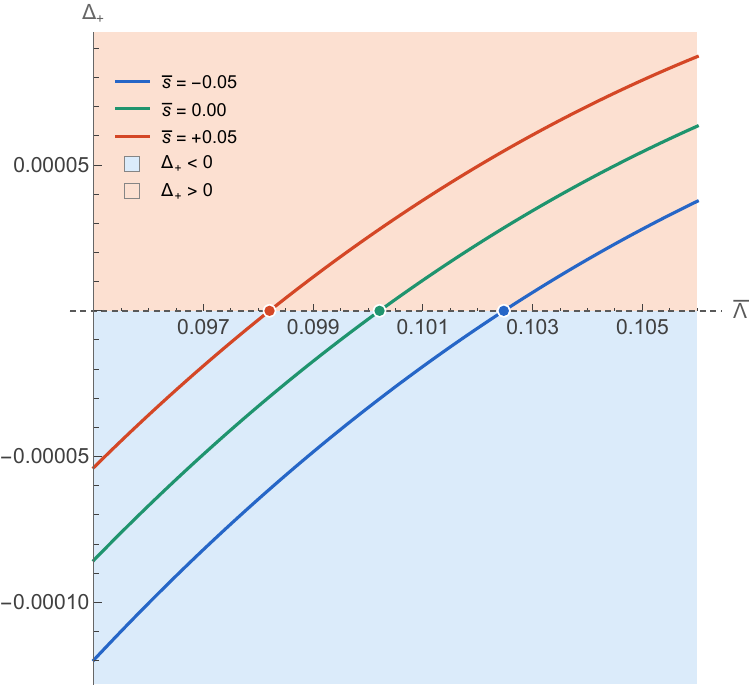}}
	\subcaptionbox{}{\includegraphics[width=0.32\textwidth]{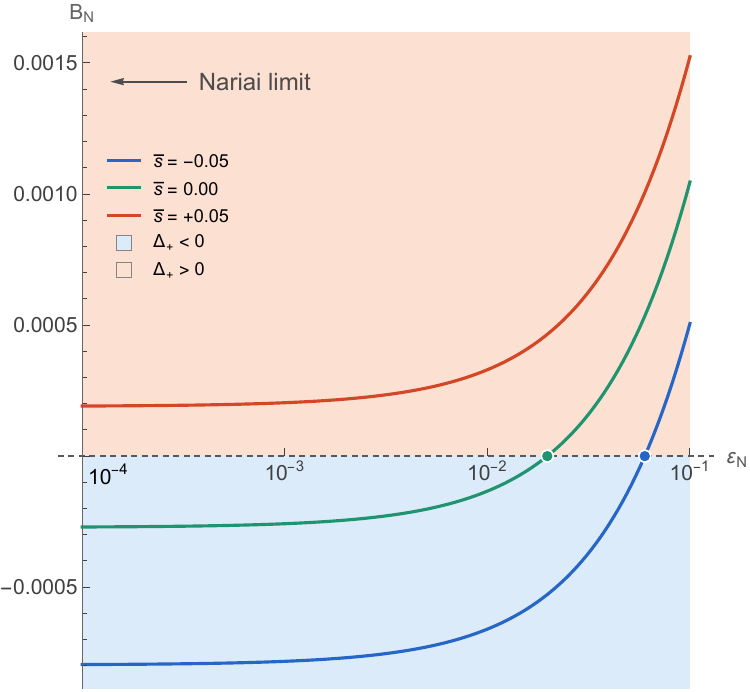}}
\caption{Chaos bound behavior of spinning particles in Kerr–Newman–dS spacetime for $\bar a=0.55$, $\bar Q=0.742$ and $\bar j=-5.00$, with $\bar s=-0.05$, $0.00$ and $+0.05$. (a) $\bar\lambda^2$ and $\bar\kappa_+^2$ as functions of $\bar\Lambda$. The dashed curve denotes $\bar\kappa_+^2$. (b) $\Delta_+$ near the first crossing. (c) $B_N$ as a function of $\epsilon_N$, with a logarithmic horizontal axis.}
	\label{fig2}
\end{figure*}

Figure~\ref{fig2} illustrates how the cosmological constant and particle spin affect the radial instability of circular orbits and the violation of the chaos bound. Panel~(a) shows the squared radial LE $\bar\lambda^2$ and the squared surface gravity $\bar\kappa_+^2$ as functions of $\bar\Lambda$. As $\bar\Lambda$ increases, $\bar\lambda^2$ initially increases slightly and subsequently decreases, whereas $\bar\kappa_+^2$ decreases monotonically and vanishes in the Nariai limit. An important feature of panel~(a) is that the violation of the chaos bound can occur even when the radial LE is decreasing. As $\bar\Lambda$ increases, the changes in the horizon geometry and the circular-orbit radius affect the two characteristic rates differently. In particular, a sufficiently rapid decrease in $\bar\kappa_+$ allows $\bar\lambda$ to exceed $\bar\kappa_+$ despite the weakening of the radial instability. The onset of the violation is therefore governed by the relative evolution of the two rates. Although the curves of $\bar\lambda^2$ for different spins remain close to one another, their intersections with $\bar\kappa_+^2$ exhibit a distinct spin dependence.

Panel~(b) resolves the first crossing of the chaos bound. For all three spin values considered, $\Delta_+$ changes from negative to positive as $\bar\Lambda$ increases. Denoting the corresponding critical cosmological constant by $\bar\Lambda_1$, we find $\bar\Lambda_1(+0.05)<\bar\Lambda_1(0.00)<\bar\Lambda_1(-0.05)$. Positive spin therefore advances the onset of the violation, whereas negative spin delays it. In the test-particle approximation, the surface gravity is independent of the particle spin. The shift in $\bar\Lambda_1$ thus arises from the spin dependence of the radial LE through the changes
in the circular-orbit radius, the conserved energy and the radial dynamics induced by the
spin--curvature coupling. Near the first crossing, increasing the particle spin raises $\Delta_+$ at fixed $\bar\Lambda$. Since $\Delta_+$ increases through zero in this region, a larger spin shifts the crossing towards smaller values of $\bar\Lambda$. This explains why the relatively small separation between the LE curves in panel~(a) gives rise to distinct critical values of $\bar\Lambda_1$ in panel~(b).

Panel~(c) examines the near-Nariai regime, where the EH and CH approach one another and both $\bar\lambda$ and $\bar\kappa_+$ tend to zero. For $\bar a=0.55$ and $\bar Q=0.742$, the double-root conditions yield $\bar\Lambda_{\rm N}\simeq0.15647916$. To resolve the relative deviation of the two rates as $\bar\Lambda\to\bar\Lambda_{\rm N}^{-}$, we introduce the dimensionless horizon separation $\epsilon_{\rm N}=\bar r_{\rm c}-\bar r_+$ and define

\begin{equation}
B_{\rm N}=\frac{1}{\epsilon_{\rm N}}\left(\frac{\bar\lambda}{\bar\kappa_+}-1\right).
\label{eq:BN}
\end{equation}

\noindent This normalization allows us to resolve the leading relative deviation from unity as the horizons coalesce. If $\bar\lambda/\bar\kappa_+$ admits a regular expansion about unity in $\epsilon_{\rm N}$, the limiting value of $B_{\rm N}$ gives the coefficient of the linear correction. Using the above equation, the chaos bound indicator can be written as

\begin{equation}
\Delta_+=\bar\kappa_+^2\epsilon_{\rm N}B_{\rm N}\left(2+\epsilon_{\rm N}B_{\rm N}\right).
\label{eq:Delta_BN}
\end{equation}

\noindent Since $2+\epsilon_{\rm N}B_{\rm N} =1+\bar\lambda/\bar\kappa_+>0$, the sign of $B_{\rm N}$ coincides with that of $\Delta_+$ for $\epsilon_{\rm N}>0$.  As shown in panel~(c), for $\bar s=-0.05$ and $0.00$, $B_{\rm N}$ changes from positive to negative as $\epsilon_{\rm N}$ decreases, indicating a second crossing at which the chaos bound is restored. For $\bar s=+0.05$, however, $B_{\rm N}$ remains positive throughout the near-Nariai region explored, and no second crossing is observed. The first crossing occurs at $\bar\Lambda_1\simeq0.10247325$, $0.10020850$ and $0.09820297$ for $\bar s=-0.05$, $0.00$ and $+0.05$, respectively. The second crossing occurs at $\bar\Lambda_2\simeq0.15641843$ for $\bar s=-0.05$ and $0.15647253$ for $\bar s=0.00$. In the spinless case, the latter lies only about $6.63\times10^{-6}$ below the Nariai boundary. Although the simultaneous vanishing of $\bar\lambda$ and $\bar\kappa_+$ implies that $\Delta_+$ tends to zero, it does not by itself establish that their ratio approaches unity. If $B_{\rm N}$ remains bounded as
$\epsilon_{\rm N}\to0^+$, Eq.~\eqref{eq:BN} implies that $\bar\lambda/\bar\kappa_+\to1$.
Meanwhile, Eq.~\eqref{eq:Delta_BN} shows that the simultaneous decrease of $\bar\kappa_+$ and
$\epsilon_{\rm N}$ suppresses the magnitude of $\Delta_+$, while its sign remains determined by
$B_{\rm N}$. The numerical results thus suggest that $\bar\lambda/\bar\kappa_+$ approaches unity from below for $\bar s=-0.05$ and $0.00$, and from above for $\bar s=+0.05$.

Taken together, panels~(b) and (c) reveal distinct roles of the cosmological constant and particle spin in the violation and restoration of the chaos bound. Increasing $\bar\Lambda$ can first induce a violation of the bound and subsequently restore it as the Nariai limit is approached. The two crossings, however, respond differently to particle spin. While the first crossing occurs for all three spin values considered, with its location shifting towards smaller $\bar\Lambda$ as the spin increases, the occurrence of the second crossing depends on the particle spin. Consequently, particle spin can alter both the onset of the violation and the number of crossings along the same path in the black hole parameter space. 
More importantly, the numerical results suggest that the particle spin can reverse the direction from which the chaos bound is approached without changing the limiting value of $\bar\lambda/\bar\kappa_+$. As the EH and CH coalesce, the two characteristic rates exhibit a common leading-order behavior, while their first relative
correction appears to depend on the particle spin. The sign of this correction determines whether the bound is satisfied or violated sufficiently close to the Nariai limit. 

\subsection{Critical curves and angular momentum constraints}
\label{sec3.2}

\begin{figure*}[htbp]
	\centering
	\subcaptionbox{}{\includegraphics[width=0.4 \textwidth]{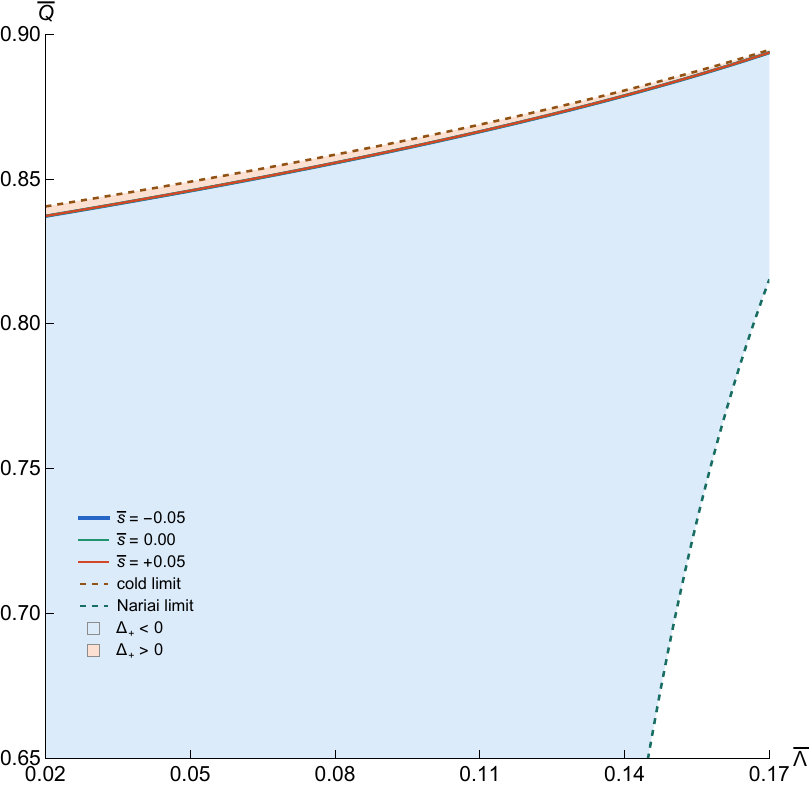}}\hspace{0.05\textwidth}
	\subcaptionbox{}{\includegraphics[width=0.4 \textwidth]{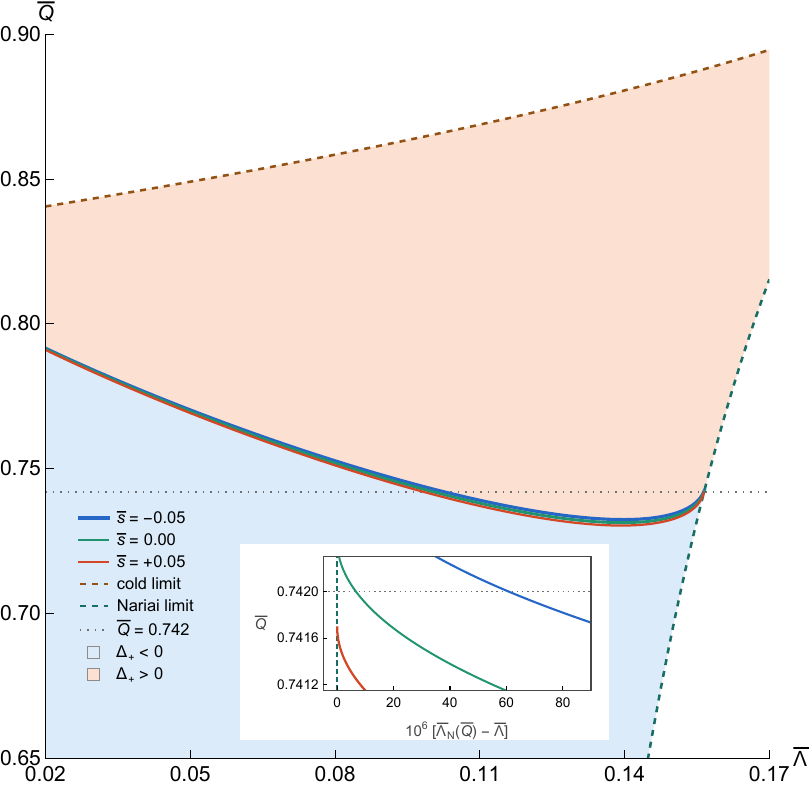}}
	\caption{Critical curves $\Delta_+=0$ in the $(\bar\Lambda,\bar Q)$ plane for $\bar a=0.55$, with (a) $\bar j=+5.00$ and (b) $\bar j=-5.00$. The shaded regions indicate the sign of $\Delta_+$ for spinless particles. The horizontal dotted line corresponds to $\bar Q=0.742$, as in Figure~\ref{fig2}. The inset in panel~(b) resolves the critical curves near the Nariai boundary using $10^6[\bar\Lambda_{\rm N}(\bar Q)-\bar\Lambda]$ as the horizontal coordinate.}
	\label{fig3}
\end{figure*}

To identify the regions of parameter space associated with the violation and restoration observed in Figure~\ref{fig2}, we extend our analysis from fixed black hole charge to the $(\bar\Lambda,\bar Q)$ plane. Figure~\ref{fig3} shows the critical curves defined by
$\Delta_+=0$ for different particle spins at fixed $\bar a=0.55$. The critical charge $\bar Q_{\rm c}$ of the black hole is determined by $\Delta_+=0$. As shown in panel~(a), for $\bar j=+5.00$, the critical charge increases monotonically with $\bar\Lambda$ and exhibits only a weak dependence on the particle spin. In the spinless case, the violation is confined to a narrow region between the dynamical critical curve and the cold limit. By contrast, for $\bar j=-5.00$ in panel~(b), the violation region expands considerably and extends well away from the cold limit. Consequently, the same black hole background can support unstable circular orbits that satisfy the bound on one angular momentum branch and violate it on the other. Since the surface gravity is independent of the particle angular momentum, this difference arises entirely from the branch dependence of the radial instability.

A distinctive feature of the negative angular momentum branch is the nonmonotonic dependence of $\bar Q_{\rm c}$ on $\bar\Lambda$. The critical charge initially decreases, reaches a minimum and subsequently increases towards the Nariai boundary. This change in slope reflects the changing relative response of the radial LE and the surface gravity to the cosmological constant. At a regular minimum of the critical curve, the two rates have equal first derivatives with respect to $\bar\Lambda$ at fixed $\bar Q$. The nonmonotonicity allows a path of fixed charge to intersect the descending and ascending branches of the critical curve, corresponding to the onset of the violation and the subsequent restoration of the bound observed in Figure~\ref{fig2}, respectively.

At fixed black hole charge, the critical values of the cosmological constant are determined by the intersections of the critical curve with the horizontal line of constant $\bar Q$. When two such intersections exist, we denote them by $\bar\Lambda_1<\bar\Lambda_2$, corresponding to the onset of violation and its subsequent restoration, respectively. At a transverse intersection, where $\partial_{\bar\Lambda}\bar Q_c\neq0$, implicit differentiation of $\bar Q_c(\bar\Lambda_i,\bar s)=\bar Q$ yields

\begin{equation}
\frac{\mathrm d\bar\Lambda_i}{\mathrm d\bar s}=-\left.\frac{\partial_{\bar s}\bar Q_{\rm c}}
{\partial_{\bar\Lambda}\bar Q_{\rm c}}\right|_{\bar\Lambda=\bar\Lambda_i},
\qquad i=1,2.
\label{eq:critical_shift}
\end{equation}

\noindent Near both intersections, the critical charge decreases with the increase of particle spin. Owing to the opposite slopes of the two branches, the first crossing shifts towards smaller $\bar\Lambda$, whereas the second moves towards the Nariai boundary. The two shifts therefore widen the interval over which the chaos bound is violated whenever both crossings are present.

The inset in panel~(b) resolves the dynamical critical curves near the Nariai boundary. At fixed \(\bar Q=0.742\), the two intersections with a given critical curve, when both exist, occur at \(\bar\Lambda_1<\bar\Lambda_2\) and correspond to the onset of violation and its subsequent restoration, respectively. As \(\bar s\) increases from \(-0.05\) to \(0.00\), the second intersection moves closer to the Nariai boundary. For $\bar s=+0.05$, no second intersection is observed within the near-Nariai region explored. In the test-particle approximation, the cold and Nariai boundaries are determined solely by the black hole geometry and are therefore independent of the particle spin. Spin--curvature coupling, however, shifts the dynamical critical curves relative to these geometric boundaries. Consequently, varying the particle spin can change the number of crossings along a fixed path in the black hole parameter space without altering the horizon degeneracy conditions. This provides a parameter-space interpretation of the spin-dependent restoration of the chaos bound and its
connection to the reversal of the direction from which the bound is approached near the Nariai limit.

\begin{figure*}[htbp]
	\centering
	\subcaptionbox{}{\includegraphics[width=0.42\textwidth]{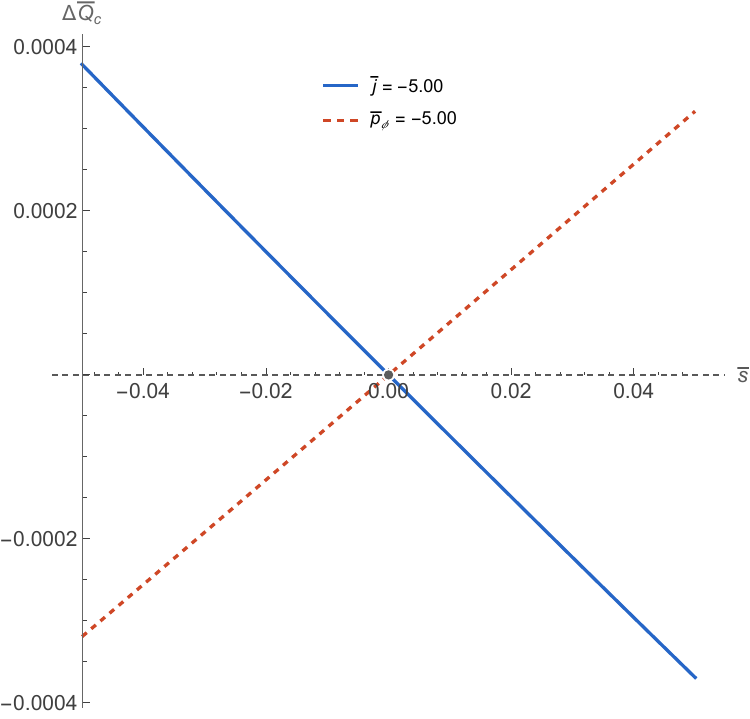}}\hspace{0.05\textwidth}
	\subcaptionbox{}{\includegraphics[width=0.42\textwidth]{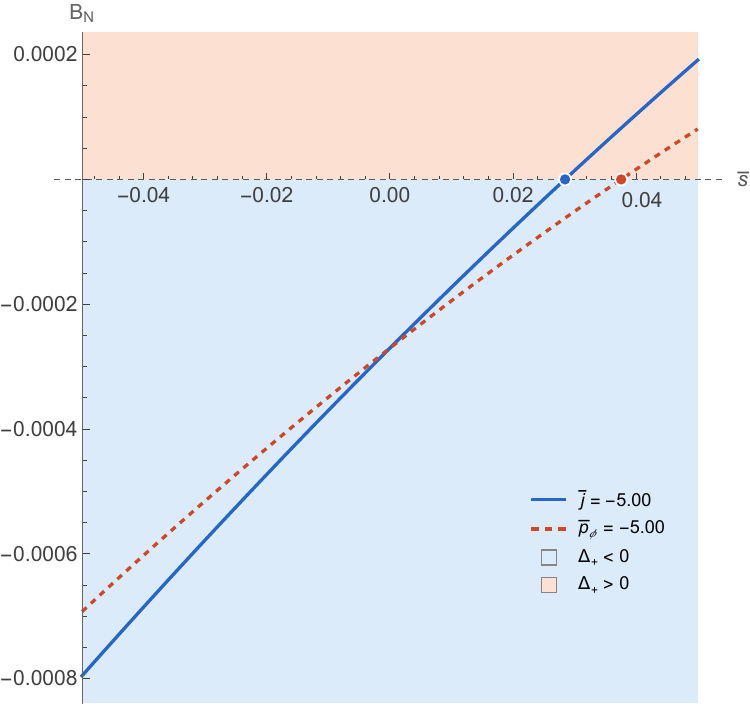}}
\caption{Spin dependence of the chaos bound behavior under two angular momentum constraints for $\bar a=0.55$. (a) Critical charge shift $\Delta\bar Q_{\rm c}=\bar Q_{\rm c}(\bar s)-\bar Q_{\rm c}(0)$ at $\bar\Lambda=0.03$. (b) Normalized deviation $B_{\rm N}$ at $\bar Q=0.742$ and $\epsilon_{\rm N}=10^{-4}$.}
\label{fig4}
\end{figure*}

An important question is whether the spin-dependent behavior of the chaos bound observed in Figures~\ref{fig2} and \ref{fig3} originates solely from the variation of the orbital angular momentum at fixed total angular momentum. As follows from Eq.~\eqref{angular}, varying the particle spin at fixed total angular momentum generally changes the orbital angular momentum. To address this question, we compare circular orbits in Figure~\ref{fig4} with fixed $\bar j=-5.00$ and those with matched $\bar p_\phi=p_\phi/M=-5.00$. In the latter case, the total specific angular momentum is adjusted to match the orbital angular momentum, while the radial linearization is performed at fixed $E$, $J$ and $s$ for each orbit. The two prescriptions coincide in the spinless limit, where $\bar j=\bar p_\phi$. Panel~(a) shows the critical charge shift $\Delta\bar Q_{\rm c}=\bar Q_{\rm c}(\bar s)-\bar Q_{\rm c}(0)$ as a function of the particle spin at $\bar\Lambda=0.03$. Both curves exhibit approximately linear behavior over the spin range considered, but their slopes have opposite signs. As the particle spin increases, the critical charge decreases at fixed total angular momentum and increases at matched orbital angular momentum. Denoting the total specific angular momentum of the critical orbit satisfying the matching condition by $\bar j_{\rm m}(\bar s)$, we obtain

\begin{equation}
\left.\frac{\mathrm d\bar Q_{\rm c}}{\mathrm d\bar s}\right|_{\bar p_\phi}
=\left.\frac{\partial\bar Q_{\rm c}}{\partial\bar s}\right|_{\bar j}
+\left.\frac{\partial\bar Q_{\rm c}}{\partial\bar j}\right|_{\bar s}
\frac{\mathrm d\bar j_{\rm m}}{\mathrm d\bar s}.
\label{eq:charge_response}
\end{equation}

\noindent The second term on the right-hand side accounts for the adjustment of the total angular momentum required to maintain the same orbital angular momentum. The opposite slopes of the two curves at $\bar s=0$ show that this additional contribution is sufficient to reverse the linear spin response of the critical charge obtained at fixed total angular momentum. Thus, whether increasing the particle spin promotes or suppresses the violation of the chaos bound depends on the prescription used to select circular orbits within the parameter range considered.

Panel~(b) shows the normalized deviation $B_{\rm N}$ as a function of the particle spin at $\bar Q=0.742$ and $\epsilon_{\rm N}=10^{-4}$. In contrast to the critical charge in panel~(a), $B_{\rm N}$ increases monotonically with $\bar s$ under both angular momentum constraints and changes sign from negative to positive at a positive critical spin. The stronger spin response of $B_{\rm N}$ at fixed total angular momentum leads to saturation of the bound at a smaller positive spin. Matching the orbital angular momentum weakens this response and shifts the critical spin towards larger positive values, while preserving the spin-induced sign change of $B_{\rm N}$.

Taken together, the two panels show that the sign of the spin response of the critical charge depends on the angular momentum constraint, whereas the spin-induced transition between satisfaction and violation of the bound near the Nariai limit persists under both prescriptions. Even for circular orbits with the same orbital angular momentum, varying the particle spin can cause the radial instability rate to cross the scale set by the surface gravity. This demonstrates that the redistribution of angular momentum at fixed $J$ is not essential for this transition. This robustness provides further evidence for the spin-induced reversal of the approach to saturation observed in Figure~\ref{fig2} and motivates an analytical investigation of the first relative correction to the near-Nariai scaling.

\section{Near-Nariai scaling and spin-dependent approach to the chaos bound}
\label{sec:spin_reversal}

The numerical results in Section~\ref{sec3.1} show that, as the Nariai limit is approached, $\Delta_+$ tends to zero from either side depending on the particle spin. Panel~(b) of Figure~\ref{fig4} further shows that the spin-induced sign reversal of $B_{\rm N}$ persists under both angular momentum constraints. Since both the radial LE and the EH surface gravity vanish in this limit, the vanishing of $\Delta_+$ alone does not establish that their ratio approaches unity.

\begin{figure}
	\centering
	\subcaptionbox{}{\includegraphics[width=0.42\textwidth]{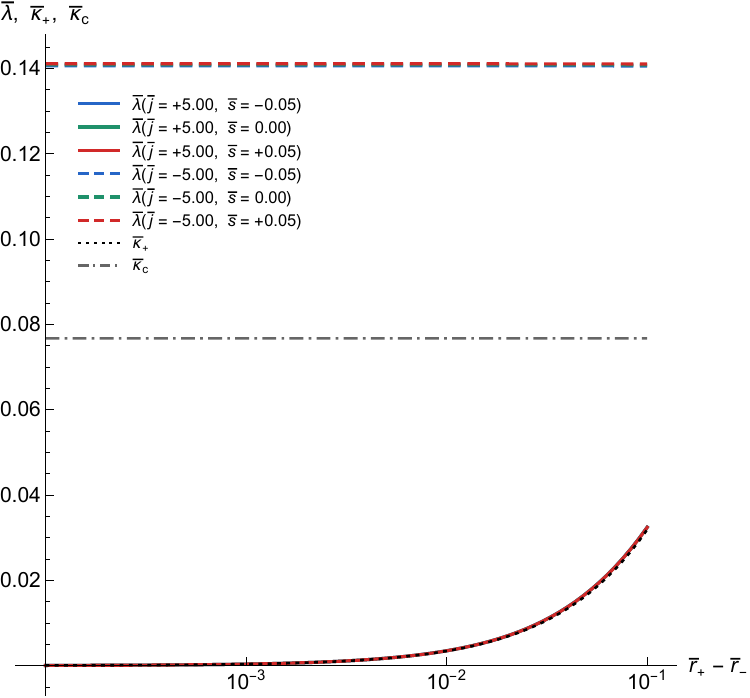}}
	\subcaptionbox{}{\includegraphics[width=0.42\textwidth]{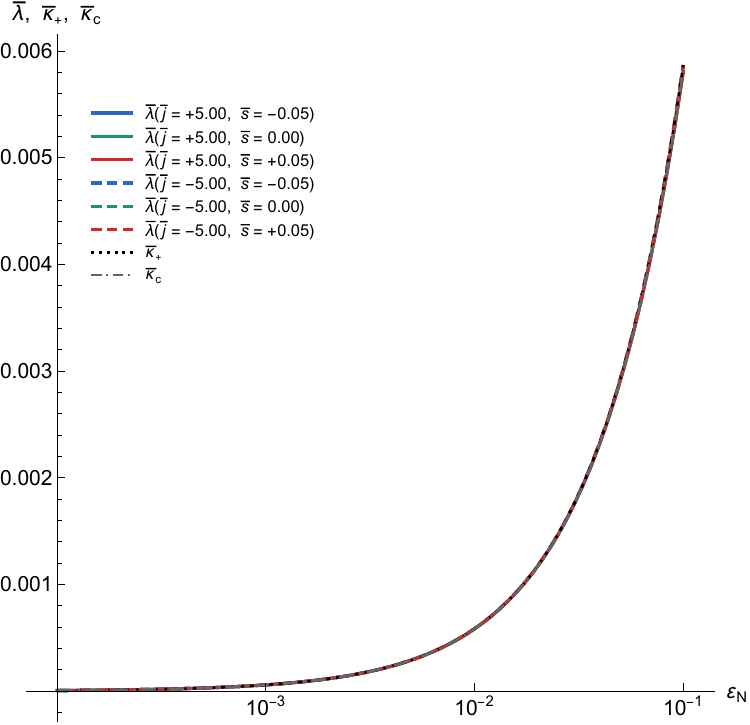}}
	\subcaptionbox{}{\includegraphics[width=0.42\textwidth]{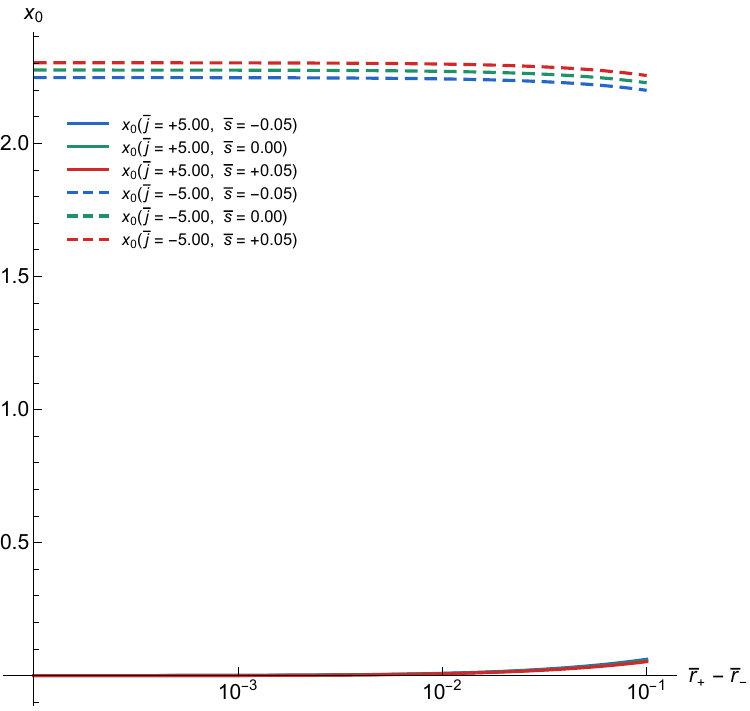}}
	\subcaptionbox{}{\includegraphics[width=0.42\textwidth]{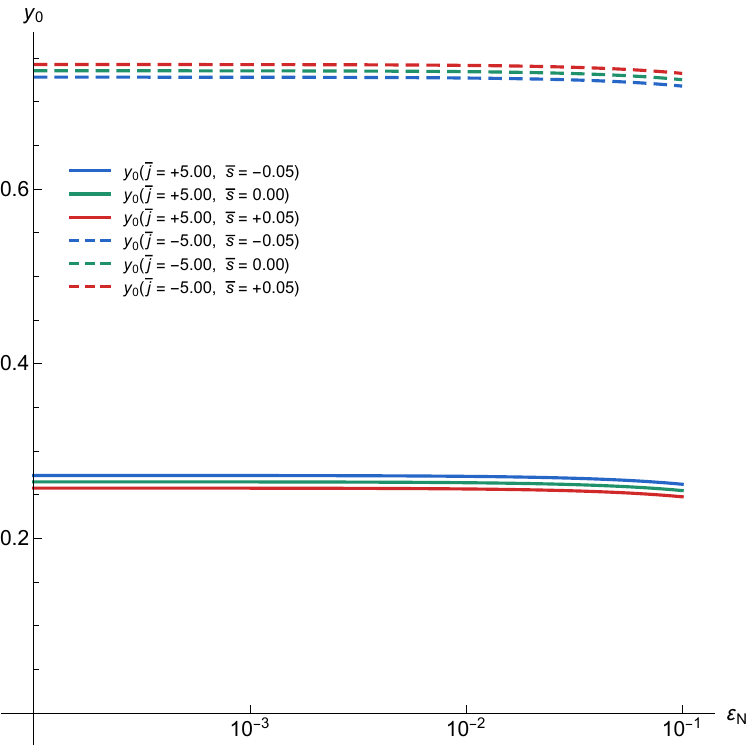}}
	\caption{Scaling of the radial LE and circular-orbit location near the cold (left column) and Nariai (right column) limits for $\bar a=0.55$, $\bar j=\pm5.00$ and $\bar s=-0.05,0.00,+0.05$. The cold limit is approached by increasing $\bar Q$ at fixed $\bar\Lambda=0.03$, and the Nariai limit by increasing $\bar\Lambda$ at fixed $\bar Q=0.742$. (a,b) Radial LE $\bar\lambda$ and surface gravities $\bar\kappa_+$ and $\bar\kappa_{\rm c}$. (c) Coordinate separation $x_0=\bar r_0-\bar r_+$. (d) Relative orbital position $y_0=(\bar r_0-\bar r_+)/(\bar r_{\rm c}-\bar r_+)$.}
	\label{fig5}
\end{figure}

The behavior of the radial LE as the EH surface gravity vanishes is particularly relevant in the context of extremal black holes. Previous studies have shown that the radial LE of an unstable circular orbit can remain finite and nonzero near extremality, leading to a violation of the chaos bound~\cite{KanGwak2022,ParkGwak2024}. In Kerr--Newman--dS spacetime, the EH surface gravity vanishes in both the cold and Nariai limits, although different pairs of horizons coalesce. This raises the question of whether the limiting behavior of the chaos bound depends on the nature of the horizon degeneracy and the associated orbital dynamics. To address this question, Figure~\ref{fig5} compares the orbital positions and radial instability rates near the two limits.

Panels~(a) and (c) illustrate the approach to the cold limit, with $x_0=\bar r_0-\bar r_+$ denoting the radial coordinate separation between the unstable circular orbit and the EH. As the black hole charge increases, the IH and EH coalesce, and $\bar\kappa_+$ vanishes while $\bar\kappa_{\rm c}$ remains finite and nonzero. The two angular momentum branches exhibit markedly different behaviors. For $\bar j=+5.00$, $x_0$ tends to zero, and the radial LE closely follows the surface gravity as both vanish. For $\bar j=-5.00$, however, both $x_0$ and the exponent approach finite nonzero values. Consequently, $\bar\lambda/\bar\kappa_+$ diverges on the latter branch, and the chaos bound remains violated sufficiently close to the cold limit. Although the particle spin modifies both the orbital position and the exponent, it does not alter this qualitative distinction over the parameter range considered. The coalescence of the IH and EH therefore does not force all exterior unstable circular orbits to approach the EH, allowing a finite radial instability rate to persist even as the surface gravity vanishes.

Panels~(b) and (d) illustrate the approach to the Nariai limit. As the cosmological constant increases, the EH and CH coalesce, and the unstable circular orbits on both angular momentum branches approach the degenerate horizon. To characterize their relative positions within the shrinking radial coordinate interval, we introduce the normalized orbital position $y_0=\frac{\bar r_0-\bar r_+}{\bar r_{\rm c}-\bar r_+}$. As shown in panel~(d), $y_0$ approaches distinct finite values on the two angular momentum branches as $\epsilon_{\rm N}\to0^+$. The positive angular momentum branch lies closer to the EH, whereas the negative angular momentum branch lies closer to the CH. Increasing the particle spin decreases $y_0$ on the former branch and increases it on the latter. The limiting value of $y_0$ thus retains its dependence on both the particle spin and angular momentum. Remarkably, despite these differences in the limiting orbital positions, the exponents on both branches and the surface gravities of the two horizons vanish simultaneously and are nearly indistinguishable at the scale of panel~(b).

The comparison between the two limits demonstrates that the vanishing of the EH surface gravity alone determines neither the violation nor the asymptotic saturation of the chaos bound. Near the cold limit, a finite radial instability rate can persist on the negative angular momentum branch, leading to a divergent ratio $\bar\lambda/\bar\kappa_+$. Near the Nariai limit, however, the numerical results suggest that the radial LE and the EH surface gravity share the same leading-order behavior, despite the persistent dependence of the limiting orbital position on both the particle spin and angular momentum. This common leading-order behavior coexists with a spin-induced reversal of the direction from which the chaos bound is approached, as indicated by panel~(c) of Figure~\ref{fig2} and panel~(b) of Figure~\ref{fig4}. The persistence of the sign reversal of $B_{\rm N}$ under both angular momentum constraints further suggests that this effect cannot be attributed solely to the redistribution of angular momentum at fixed $J$. These observations raise two closely related questions: why the spin and angular momentum dependence of the limiting orbital position drops out of the leading-order scaling of the radial LE, and how the particle spin can reverse the sign of the first relative correction. To address these questions, we perform a near-Nariai expansion at fixed black hole rotation parameter and charge.

\subsection{Limiting orbital positions and asymptotic saturation}
\label{sec4.1}

For notational simplicity, we set $M=1$ and suppress the bars on the radial coordinate and black hole parameters in this section. To resolve the shrinking radial interval between the EH and CH, we introduce the scaled coordinate $y=(r-r_+)/\epsilon_{\rm N}$, with $y(r_0)=y_0$. Expanding the radial metric function about the Nariai double root $r_{\rm N}$, we obtain

\begin{equation}
\Delta_r(r)=\epsilon_{\rm N}^2y(1-y)
\left[g+h\left(y-\frac12\right)\epsilon_{\rm N}\right]
+O(\epsilon_{\rm N}^4),
\label{eq:Nariai_Delta_expansion}
\end{equation}

\noindent where

\begin{equation}
g=-\frac12\Delta_r''(r_{\rm N})
=2\Lambda_{\rm N}r_{\rm N}^2+\frac{\Lambda_{\rm N}a^2}{3}-1,
\qquad
h=-\frac16\Delta_r'''(r_{\rm N})
=\frac43\Lambda_{\rm N}r_{\rm N}.
\label{eq:Nariai_gh}
\end{equation}

\noindent Here and below, the subscript $\rm N$ denotes evaluation at the Nariai limit. We restrict our analysis to $g>0$, thereby excluding the ultracold limit.

The circular-orbit conditions determine the limiting relative orbital position $y_{\rm N}=\lim_{\epsilon_{\rm N}\to0^+}y_0$. As derived in Appendix~\ref{app:near_nariai}, we obtain

\begin{equation}
y_{\rm N}=\frac12\left[
1-\frac{U'_{\rm N}}{\sqrt{g+(U'_{\rm N})^2}}
\right],
\label{eq:Nariai_orbit_position}
\end{equation}

\noindent where $U$ is defined in Eq.~\eqref{eq:Nariai_radial_temporal}. Since $U'_{\rm N}$ is odd under $\bar j\to-\bar j$ at fixed $\bar s$, the two angular momentum branches satisfy

\begin{equation}
y_{\rm N}(\bar s,\bar j)+y_{\rm N}(\bar s,-\bar j)=1.
\label{eq:Nariai_orbit_symmetry}
\end{equation}

\noindent This relation explains the asymptotic symmetry of the two orbital branches about the midpoint of the radial coordinate interval between the EH and CH observed in panel (d) of Figure~\ref{fig5}. It further implies that the two branches respond to variations in the particle spin with equal magnitude and opposite signs, accounting for the opposite shifts of their limiting orbital positions.

Although $y_{\rm N}$ depends on both the particle spin and angular momentum, this dependence cancels from the leading-order contribution to the exponent. In particular, the geometric terms entering Eq.~\eqref{eq:Nariai_LE_exact} satisfy

\begin{align}
\frac14(\Delta'_0)^2-\frac12\Delta_0\Delta''_0
&=\frac{g^2\epsilon_{\rm N}^2}{4}
\left[(1-2y_0)^2+4y_0(1-y_0)\right]
+O(\epsilon_{\rm N}^3)
\nonumber\\
&=\frac{g^2}{4}\epsilon_{\rm N}^2
+O(\epsilon_{\rm N}^3).
\label{eq:Nariai_cancellation}
\end{align}

\noindent where $\Delta_0=\Delta_r(r_0)$. The remaining term in the numerator of Eq.~\eqref{eq:Nariai_LE_exact} first contributes at $O(\epsilon_{\rm N}^3)$, while the denominator reduces to $A_{\rm N}^2+O(\epsilon_{\rm N})$. Consequently, the radial LE and the surface gravities of the two horizons satisfy

\begin{equation}
\lambda=\frac{g}{2A_{\rm N}}\epsilon_{\rm N}+O(\epsilon_{\rm N}^2),\quad
\kappa_+=\frac{g}{2A_{\rm N}}\epsilon_{\rm N}+O(\epsilon_{\rm N}^2),\quad
\kappa_{\rm c}=\frac{g}{2A_{\rm N}}\epsilon_{\rm N}+O(\epsilon_{\rm N}^2),
\label{eq:Nariai_leading}
\end{equation}

\noindent where $A_{\rm N}=r_{\rm N}^2+a^2$. It follows that

\begin{equation}
\lim_{\epsilon_{\rm N}\to0^+}\frac{\lambda}{\kappa_+}=1.
\label{eq:Nariai_saturation}
\end{equation}

\noindent Thus, although the limiting orbital position retains its dependence on the particle spin and angular momentum, the leading-order radial instability rate is determined entirely by the background geometry. This cancellation establishes the asymptotic saturation of the chaos bound for both angular momentum branches and explains the near coincidence of the exponents and the two surface gravities in panel (b) of Figure~\ref{fig5}.

\subsection{Spin-induced reversal of the approach to saturation}
\label{sec4.2}

The spin dependence becomes manifest in the first relative correction. Retaining the next-to-leading-order terms, we find

\begin{equation}
\frac{\lambda}{\kappa_+}
=1+b_{\rm N}(\bar s,\bar j)\epsilon_{\rm N}
+O(\epsilon_{\rm N}^2),
\label{eq:Nariai_ratio_expansion}
\end{equation}

\noindent with

\begin{align}
b_{\rm N}(\bar s,\bar j)
=\frac{h}{g}y_{\rm N}^2(3-2y_{\rm N})
-\frac{2r_{\rm N}y_{\rm N}}{A_{\rm N}}
+\frac{2[y_{\rm N}(1-y_{\rm N})]^{3/2}}
{\sqrt g}\,U''_{\rm N}
-\frac{\sqrt{gy_{\rm N}(1-y_{\rm N})}}
{A_{\rm N}}H_{\rm N}.
\label{eq:Nariai_coefficient}
\end{align}

\noindent The dependence on the fixed background parameters is suppressed for brevity. The spin dependence of $b_{\rm N}$ enters through the limiting orbital position $y_{\rm N}$,
the second radial derivative $U''_{\rm N}$ and the regular contribution $H_{\rm N}$ to the
temporal evolution. The explicit expressions for $U$ and $H$ are given in
Appendix~\ref{app:near_nariai}. In particular, Eq.~\eqref{eq:Nariai_ratio_expansion} identifies $b_{\rm N}$ with the limiting value of the normalized deviation $B_{\rm N}$ introduced in Eq.~\eqref{eq:BN}.

Combining Eqs.~\eqref{eq:Nariai_leading} and~\eqref{eq:Nariai_ratio_expansion}, we obtain

\begin{equation}
\Delta_+=\frac{g^2}{2A_{\rm N}^2}
b_{\rm N}(\bar s,\bar j)\epsilon_{\rm N}^3
+O(\epsilon_{\rm N}^4).
\label{eq:Nariai_indicator_scaling}
\end{equation}

\noindent For $b_{\rm N}\ne0$, the chaos-bound indicator vanishes cubically with the horizon separation. Its sign is determined by $b_{\rm N}$, with positive and negative values corresponding to an approach to the bound from above and below, respectively.

For the parameters of Figure~\ref{fig2}, $\bar a=0.55$, $\bar Q=0.742$ and $\bar j=-5.00$, Eq.~\eqref{eq:Nariai_coefficient} yields $b_{\rm N}=-7.9662\times10^{-4}$, $-2.7174\times10^{-4}$ and $1.8970\times10^{-4}$ for $\bar s=-0.05$, $0.00$ and $+0.05$, respectively, in agreement with the numerical behavior of $B_{\rm N}$ in panel (c) of Figure~\ref{fig2}. The negative values of $b_{\rm N}$ explain the restoration of the chaos bound near the Nariai limit in this figure, whereas the positive value for $\bar s=+0.05$ explains the persistence of the violation. For comparison, $b_{\rm N}$ remains negative on the positive angular momentum branch for all three spin values considered. Thus, for the background parameters considered, the spin-induced reversal of the approach to saturation occurs on the negative angular momentum branch. Expanding about $\bar s=0$, we further obtain

\begin{equation}
b_{\rm N}(\bar s,-5.00)
=-2.7174\times10^{-4}
+9.8614\times10^{-3}\bar s
+O(\bar s^2).
\label{eq:Nariai_spin_expansion}
\end{equation}

\noindent The small negative spin-independent contribution is overcome by the positive linear spin response, allowing a small positive spin to reverse the sign of the first relative correction. Solving $b_{\rm N}(\bar s_{\rm c},-5.00)=0$ using the full expression in Eq.~\eqref{eq:Nariai_coefficient} gives $\bar s_{\rm c}\simeq0.028607$, in close agreement with $\bar s_*\simeq0.028455$ obtained at $\epsilon_{\rm N}=10^{-4}$ under the fixed total angular momentum constraint in panel (b) of Figure~\ref{fig4}. At $\bar s=\bar s_{\rm c}$, the cubic contribution to $\Delta_+$ vanishes, and the direction of approach is determined by higher-order corrections.

We now extend the near-Nariai analysis to circular orbits with matched orbital angular momentum. Combining Eqs.~\eqref{eq:Nariai_W}, ~\eqref{A.14} and~\eqref{eq:Nariai_energy}, we obtain

\begin{equation}
\bar p_{\phi,{\rm N}}
=
\frac{\bar j}{1+a\bar s/r_{\rm N}^{2}}.
\label{eq:p_phi_N}
\end{equation}

\noindent Consequently, the limiting total angular momentum satisfying the matching condition is given by

\begin{equation}
\bar j_{\rm N}(\bar s)
=
\bar p_\phi
\left(1+\frac{a\bar s}{r_{\rm N}^{2}}\right).
\label{eq:matched_j_N}
\end{equation}

For a smooth circular-orbit branch, the total angular momentum satisfying the matching condition differs from $\bar j_{\rm N}$ by $O(\epsilon_{\rm N})$. Since the leading-order ratio $\lambda/\kappa_+$ is independent of the particle angular momentum, this difference contributes only at $O(\epsilon_{\rm N}^{2})$. The first relative correction under the matched orbital angular momentum constraint is therefore determined by

\begin{equation}
b_{\rm N}^{(\bar p_\phi)}(\bar s)
=
b_{\rm N}\bigl(\bar s,\bar j_{\rm N}(\bar s)\bigr).
\label{eq:matched_b_N}
\end{equation}

\noindent For $\bar p_\phi=-5.00$, we obtain $b_{\rm N}^{(\bar p_\phi)}=-6.9380\times10^{-4}$, $-2.7174\times10^{-4}$ and $7.9237\times10^{-5}$ for $\bar s=-0.05$, $0.00$ and $+0.05$, respectively. The corresponding critical spin is $\bar s_{\rm c}\simeq0.037782$, in close agreement with the numerical value $\bar s^*\simeq0.037569$ obtained at $\epsilon_{\rm N}=10^{-4}$ in panel~(b) of Figure~\ref{fig4}. Matching the orbital angular momentum thus shifts the critical spin towards larger positive values without eliminating the spin-induced reversal of the approach to saturation.

\section{Conclusions and discussion}
\label{sec5}

We have investigated the radial LE of unstable circular orbits of neutral spinning test particles in Kerr--Newman--dS spacetime and its relation to the chaos bound. Our main finding is that, near the Nariai limit, the background geometry determines the leading-order scaling of the radial instability rate, while the spin--curvature coupling can reverse the direction of approach to the bound without altering its asymptotic saturation. On the negative angular momentum branch, the chaos bound can be violated and subsequently restored as the cosmological constant increases. By shifting the critical curves of the chaos bound, the particle spin can prevent this restoration. For the parameters considered, changing from fixed total angular momentum to matched orbital angular momentum reverses the spin response of the critical charge, whereas the spin-induced reversal of the direction of approach to saturation persists under both prescriptions. This indicates that the latter effect cannot be attributed solely to the variation of the orbital angular momentum at fixed total angular momentum.

Although the EH surface gravity vanishes in both the cold and Nariai limits, the chaos bound exhibits distinct asymptotic behaviors. In the cold limit, the exponent can remain finite and nonzero on the negative angular momentum branch. In the Nariai limit, the limiting relative orbital position retains its dependence on the particle spin and angular momentum. We analytically show that this dependence cancels entirely from the leading-order contribution to the exponent, yielding $\bar\lambda/\bar\kappa_+\to1$ on both angular momentum branches. The first relative correction to this ratio is governed by the coefficient $b_{\rm N}$. For $b_{\rm N}\neq0$, $\Delta_+$ vanishes cubically with the horizon separation, with its sign determined by $b_{\rm N}$. The particle spin can reverse the sign of this coefficient, thereby switching the approach to saturation from below to above. The contrast between the two limits demonstrates that the limiting behavior of the chaos bound depends on the nature of the horizon degeneracy and the associated orbital dynamics, rather than on the vanishing of the  surface gravity alone.

\appendix
\section{Appendix: Derivation of the near-Nariai expansion}
\label{app:near_nariai}

In this Appendix, we derive the near-Nariai expansions underlying the analytical results of Section~\ref{sec:spin_reversal}. Starting from the circular-orbit conditions and the radial LE given in Eqs.~\eqref{eq:circular_conditions} and~\eqref{eq:LE}, we determine the limiting relative orbital position, the common leading-order scaling of the exponent and the two horizon surface gravities, and the first relative correction to $\lambda/\kappa_+$. Following Section~\ref{sec:spin_reversal}, we set $M=1$ and expand in $\epsilon_{\rm N}=r_{\rm c}-r_+$ at fixed $a$ and $Q$.

\paragraph{Horizon expansion.}

The radial metric function factorizes as

\begin{equation}
\Delta_r=(r-r_+)(r_{\rm c}-r)\mathcal G(r),
\qquad
\mathcal G(r)=\frac{\Lambda}{3}(r-r_-)(r-r_{\rm n}).
\label{eq:Nariai_factorization}
\end{equation}

\noindent Let $r_{\rm m}=(r_++r_{\rm c})/2$. Adding and subtracting the horizon equations evaluated at $r_{\rm m}\pm\epsilon_{\rm N}/2$ gives $\Delta_r(r_{\rm m})=O(\epsilon_{\rm N}^2)$ and $\Delta_r'(r_{\rm m})=O(\epsilon_{\rm N}^2)$. Since $\partial_\Lambda\Delta_r$ and $\Delta_r''$ are both nonzero at the Nariai double root for $g>0$, it follows that

\begin{equation}
r_{\rm m}=r_{\rm N}+O(\epsilon_{\rm N}^2),
\qquad
\Lambda=\Lambda_{\rm N}+O(\epsilon_{\rm N}^2).
\label{eq:Nariai_midpoint}
\end{equation}

\noindent The other two roots remain simple and hence shift only at $O(\epsilon_{\rm N}^2)$. At $r=r_++y\epsilon_{\rm N}$ we thus have $\mathcal G=g+h(y-1/2)\epsilon_{\rm N}+O(\epsilon_{\rm N}^2)$, with $g$ and $h$ given in Eq.~\eqref{eq:Nariai_gh}. Eq.~\eqref{eq:Nariai_factorization} then yields Eq.~\eqref{eq:Nariai_Delta_expansion}.

\paragraph{Reformulation of the radial LE.}

To isolate the horizon factors in the radial equation, we introduce the rescaled functions

\begin{equation}
\mathcal R=\Delta_r^2\mathcal P,\qquad
\mathcal D=\frac{\Delta_r}{\mathcal H}.
\label{eq:Nariai_rescaled_functions}
\end{equation}

\noindent At a circular orbit, $\mathcal P_0=\mathcal P'_0=0$ implies $\mathcal R_0=\mathcal R'_0=0$ and $\mathcal R''_0=\Delta_0^2\mathcal P''_0$, where $\Delta_0=\Delta_r(r_0)$. Hence Eq.~\eqref{eq:LE} becomes

\begin{equation}
\lambda^2=\frac{\mathcal R''_0}{2\mathcal D_0^2}.
\label{eq:Nariai_LE_rescaled}
\end{equation}

\noindent All radial derivatives are taken at fixed $E$, $\bar j$, $\bar s$ and background parameters before taking the Nariai limit.

Defining $A=r^2+a^2$ and the auxiliary combination $L=\Xi\bar j-aE$, we introduce

\begin{equation}
F=\frac{1}{r^3}-\frac{Q^2}{r^4}-\frac{\Lambda}{3},
\qquad
K=-F-rF'=\frac{2}{r^3}-\frac{3Q^2}{r^4}+\frac{\Lambda}{3},
\qquad
\mathcal C=1-\bar s^2 F .
\label{eq:Nariai_auxiliary_functions}
\end{equation}

\noindent Using the expressions for $p_t$ and $p_\phi$ derived in Section~\ref{sec2.2}, we obtain

\begin{align}
P&=-A p_t-a\Xi p_\phi
=\frac{r^2E-aL+\bar s(aE-r^2FL)}{\mathcal C},
\label{eq:Nariai_P}\\
X&=a p_t+\Xi p_\phi=\frac{L-\bar s E}{\mathcal C},
\qquad W=r^2+X^2 .
\label{eq:Nariai_W}
\end{align}

\noindent The mass-shell condition then gives $\mathcal R=P^2-\Delta_r W$.

To evaluate $\mathcal D$, consider the orthonormal coframe on the equatorial plane,

\begin{equation}
e^{(0)}=\frac{\sqrt{\Delta_r}}{r}
\left(dt-\frac{a}{\Xi}d\phi\right),\quad
e^{(1)}=\frac{r}{\sqrt{\Delta_r}}dr,\quad
e^{(3)}=\frac{1}{r}\left(\frac{A}{\Xi}d\phi-a\,dt\right).
\label{eq:Nariai_frame}
\end{equation}

\noindent In this frame, $p^{(0)}=P/(r\sqrt{\Delta_r})$, $p^{(1)}=\sqrt{\Delta_r}\,p_r/r$ and $p^{(3)}=X/r$. The independent nonzero curvature components restricted to these directions are $R_{(0)(1)(0)(1)}=-K$ and $R_{(0)(3)(0)(3)}=-R_{(1)(3)(1)(3)}=F$. Substitution into Eq.~\eqref{eq:auxiliary_velocity}, together with $p^\mu p_\mu=-1$, gives

\begin{equation}
\bigl(v^{(0)},v^{(1)},v^{(3)}\bigr)
\propto
\bigl(\mathcal C p^{(0)},\mathcal C p^{(1)},
(1+\bar s^2K)p^{(3)}\bigr).
\label{eq:Nariai_velocity}
\end{equation}

\noindent The common factor cancels in $v^r/v^t$. Transforming back to the coordinate basis and using Eq.~\eqref{eq:radial_velocity}, we find

\begin{equation}
\mathcal D=\frac{AP}{\Delta_r}
+\frac{aX(1+\bar s^2K)}{\mathcal C}.
\label{eq:Nariai_D}
\end{equation}

\noindent Thus, with

\begin{equation}
U=\frac{P}{\sqrt W},\qquad
H=\frac{aX(1+\bar s^2K)}{\mathcal C\sqrt W},
\label{eq:Nariai_radial_temporal}
\end{equation}

\noindent we have $\mathcal R=W(U^2-\Delta_r)$ and $\mathcal D=\sqrt W(AU/\Delta_r+H)$. Both $U$ and $H$ are regular for finite conserved quantities and $\mathcal C_{\rm N}\ne0$.

On the future-directed branch, the circular-orbit conditions give

\begin{equation}
U_0=\sqrt{\Delta_0},\qquad
U'_0=\frac{\Delta'_0}{2\sqrt{\Delta_0}}.
\label{eq:Nariai_circular_conditions}
\end{equation}

\noindent Using these relations in Eq.~\eqref{eq:Nariai_LE_rescaled}, we obtain

\begin{equation}
\lambda^2=
\frac{\frac14(\Delta'_0)^2-\frac12\Delta_0\Delta''_0
	+\Delta_0^{3/2}U''_0}
{\left(A_0+H_0\sqrt{\Delta_0}\right)^2}.
\label{eq:Nariai_LE_exact}
\end{equation}

\paragraph{Limiting orbital position.}

The double-root conditions imply $r_{\rm N}^4F_{\rm N}=a^2$ and hence $\mathcal C_{\rm N}=1-a^2\bar s^2/r_{\rm N}^4$. For $\mathcal C_{\rm N}\ne0$, the first relation in Eq.~\eqref{eq:Nariai_circular_conditions} reduces to

\begin{equation}
P_{\rm N}=\frac{A_{\rm N}E_{\rm N}-a\Xi_{\rm N}\bar j}{1-a\bar s/r_{\rm N}^2}=0.
\label{A.14}
\end{equation}

\noindent The limiting specific energy is therefore

\begin{equation}
E_{\rm N}=\frac{a\Xi_{\rm N}\bar j}{A_{\rm N}},
\label{eq:Nariai_energy}
\end{equation}

\noindent which is independent of the particle spin at fixed $\bar j$.  For $a>0$, the limiting Killing energy is negative on the negative angular momentum branch. This is compatible with future-directed timelike motion, since the stationary Killing vector becomes spacelike in the ergoregion. The physical admissibility of the orbit is therefore determined by the future-directed and timelike conditions in Eq.~\eqref{eq:timelike}, independently of the sign of $E$. For $0<y_{\rm N}<1$, the second relation gives

\begin{equation}
U'_{\rm N}=
\frac{\sqrt g(1-2y_{\rm N})}
{2\sqrt{y_{\rm N}(1-y_{\rm N})}},
\label{eq:Nariai_U_prime}
\end{equation}

\noindent which yields Eq.~\eqref{eq:Nariai_orbit_position}. At fixed $\bar s$, $E_{\rm N}$ is linear in $\bar j$. Consequently, $P'_{\rm N}$ is odd in $\bar j$, whereas $W_{\rm N}$ is even. Since $P_{\rm N}=0$, $U'_{\rm N}=P'_{\rm N}/\sqrt{W_{\rm N}}$ is odd under $\bar j\to-\bar j$. Eq.~\eqref{eq:Nariai_orbit_position} therefore implies that the two limiting orbital positions are symmetric about $y=1/2$.

\paragraph{First relative correction.}

For a smooth branch with $y_0=y_{\rm N}+O(\epsilon_{\rm N})$, let $z_{\rm N}=y_{\rm N}-1/2$ and $f_{\rm N}=y_{\rm N}(1-y_{\rm N})$. Using $\partial_r=\epsilon_{\rm N}^{-1}\partial_y$ at fixed background parameters in Eq.~\eqref{eq:Nariai_Delta_expansion} gives

\begin{equation}
\frac14(\Delta'_0)^2-\frac12\Delta_0\Delta''_0
=\frac{g^2}{4}\epsilon_{\rm N}^2
+ghz_{\rm N}\left(\frac34-z_{\rm N}^2\right)\epsilon_{\rm N}^3
+O(\epsilon_{\rm N}^4).
\label{eq:Nariai_geometric_expansion}
\end{equation}

\noindent Since $(1-2y)^2/4+y(1-y)=1/4$, the first-order shift in $y_0$ does not enter this expression through $O(\epsilon_{\rm N}^3)$. The remaining terms in Eq.~\eqref{eq:Nariai_LE_exact} satisfy

\begin{align}
\Delta_0^{3/2}U''_0
&=(gf_{\rm N})^{3/2}U''_{\rm N}\epsilon_{\rm N}^3
+O(\epsilon_{\rm N}^4),
\label{eq:Nariai_U_expansion}\\
A_0+H_0\sqrt{\Delta_0}
&=A_{\rm N}+
\left(2r_{\rm N}z_{\rm N}+\sqrt{gf_{\rm N}}H_{\rm N}\right)
\epsilon_{\rm N}+O(\epsilon_{\rm N}^2).
\label{eq:Nariai_denominator}
\end{align}

\noindent Combining these results, we obtain

\begin{equation}
\lambda=\frac{g\epsilon_{\rm N}}{2A_{\rm N}}
\left[1+c_\lambda\epsilon_{\rm N}+O(\epsilon_{\rm N}^2)\right],
\label{eq:Nariai_lambda_expansion}
\end{equation}

\noindent where

\begin{equation}
c_\lambda=
\frac{2h}{g}z_{\rm N}\left(\frac34-z_{\rm N}^2\right)
+\frac{2f_{\rm N}^{3/2}}{\sqrt g}U''_{\rm N}
-\frac{2r_{\rm N}z_{\rm N}+\sqrt{gf_{\rm N}}H_{\rm N}}{A_{\rm N}}.
\label{eq:Nariai_c_lambda}
\end{equation}

\noindent Eq.~\eqref{eq:Nariai_factorization} likewise gives

\begin{align}
\kappa_+&=\frac{\epsilon_{\rm N}\mathcal G(r_+)}{2A_+}
=\frac{g\epsilon_{\rm N}}{2A_{\rm N}}
\left[1+c_\kappa\epsilon_{\rm N}+O(\epsilon_{\rm N}^2)\right],
\label{eq:Nariai_kappa_expansion}\\
\kappa_{\rm c}&=\frac{\epsilon_{\rm N}\mathcal G(r_{\rm c})}{2A_{\rm c}}
=\frac{g\epsilon_{\rm N}}{2A_{\rm N}}+O(\epsilon_{\rm N}^2),
\label{eq:Nariai_kappa_c_expansion}
\end{align}

\noindent where $c_\kappa=r_{\rm N}/A_{\rm N}-h/(2g)$. Taking the ratio of Eqs.~\eqref{eq:Nariai_lambda_expansion} and~\eqref{eq:Nariai_kappa_expansion}, and comparing with Eq.~\eqref{eq:Nariai_ratio_expansion}, we obtain

\begin{equation}
b_{\rm N}(\bar s,\bar j)=c_\lambda-c_\kappa.
\label{eq:bN_coefficients}
\end{equation}

\noindent Using the identity $2z_{\rm N}(3/4-z_{\rm N}^2)+1/2=y_{\rm N}^2(3-2y_{\rm N})$, we recover the explicit expression for $b_{\rm N}$ given in Eq.~\eqref{eq:Nariai_coefficient}.

\end{document}